\documentclass[11pt]{article}

\usepackage[preprint]{acl}

\usepackage{times}
\usepackage{latexsym}
\usepackage[T1]{fontenc}
\usepackage[utf8]{inputenc}
\usepackage{microtype}
\usepackage{inconsolata}
\usepackage{graphicx}
\usepackage{booktabs}
\usepackage{tabularx}
\usepackage{xcolor}
\usepackage{amssymb}  

\newcommand{\cmpItems}{98}
\newcommand{\cmpItemsComputation}{25}
\newcommand{\cmpItemsLiterature}{7}
\newcommand{\cmpItemsAbstain}{16}
\newcommand{\cmpItemsDefinition}{8}
\newcommand{\cmpItemsKnowledge}{42}
\newcommand{\cmpChatqecPctMin}{85}
\newcommand{\cmpChatqecPctMax}{89}
\newcommand{\cmpBarePctMin}{49}
\newcommand{\cmpBarePctMax}{63}

\newcommand{\cmpMuseChatqecInvented}{3}

\newcommand{\cmpClaudeChatqecTotal}{85.3}

\newcommand{\cmpGeminiChatqecTotal}{87.7}
\newcommand{\cmpGeminiChatqecInvented}{0.7}

\newcommand{\cmpMuseBareInvented}{18}
\newcommand{\cmpMuseBareFabricated}{2.3}

\newcommand{\cmpGemmaBareFabricated}{1}

\newcommand{\cmpClaudeBareTotal}{51}

\newcommand{\cmpGeminiBareTotal}{61.3}
\newcommand{\cmpGeminiBareInvented}{12.3}

\newcommand{\cmpGeminiBareComputation}{3.7}

\title{ChatQEC: An Assistant for Quantum Error Correction\\
with Cited Answers, Simulations, and Hardware Runs%
\thanks{This manuscript has been authored by UT-Battelle, LLC, under contract
DE-AC05-00OR22725 with the US Department of Energy (DOE). The US government
retains and the publisher, by accepting the article for publication, acknowledges
that the US government retains a nonexclusive, paid-up, irrevocable, worldwide
license to publish or reproduce the published form of this manuscript, or allow
others to do so, for US government purposes. DOE will provide public access to
these results of federally sponsored research in accordance with the DOE Public
Access Plan (\protect\url{https://energy.gov/downloads/doe-public-access-plan}).}}

\author{
 \textbf{Sharmin Afrose\textsuperscript{1}},
 \textbf{Vicente A. Leyton-Ortega\textsuperscript{1}},
 \textbf{Ethan Seefried\textsuperscript{1}},
 \textbf{Nicholas Stapleton\textsuperscript{2}},
\\
 \textbf{Sangram Deshpande\textsuperscript{3}},
 \textbf{Seung-Hwan Lim\textsuperscript{1}},
 \textbf{Travis S. Humble\textsuperscript{1}},
 \textbf{Tirthankar Ghosal\textsuperscript{1}}
\\
\\
 \textsuperscript{1}Oak Ridge National Laboratory,
 \textsuperscript{2}University of Tennessee, Knoxville,
\\
 \textsuperscript{3}North Carolina State University
\\
 \small{
   \textbf{Correspondence:} \href{mailto:afroses@ornl.gov}{afroses@ornl.gov}
 }
}

\begin{document}
\maketitle

\begin{abstract}
Quantum computers need quantum error correction (QEC) to run long computations, yet QEC is hard to learn and its software hard to use. General-purpose chat models do not close the gap: they quote wrong thresholds, confuse code parameters, and often cannot run the circuit they describe. We present ChatQEC, an assistant that answers QEC questions only from evidence it can cite or from a tool it actually ran, and refuses when it has neither. It combines a curated canonical wiki and a typed source registry with hybrid, authority-aware retrieval, and a tool loop in which the model can call 28 tools for QEC simulation, decoding, fault-tolerant compilation, and running circuits on IBM Quantum and IQM hardware. In one conversation, a learner can go from a cited definition to a simulated circuit to that circuit mapped onto a real device, and a researcher can compare decoders without writing a script. The ChatQEC web interface provides clickable citations and each tool's input and output. We evaluate tool use on two external QEC benchmarks, decoder-bench and FTPrimitiveBench, and compare ChatQEC with the same models answering without retrieval or tools. On \cmpItems{} questions, four models pass \cmpChatqecPctMin--\cmpChatqecPctMax\% with ChatQEC and \cmpBarePctMin--\cmpBarePctMax\% without it, with the gain in computation and literature. ChatQEC is available at \url{https://github.com/QSCSoftwareEcosystem/ChatQEC}, and a narrated video is provided as supplementary material.
\end{abstract}

\section{Introduction}
\label{sec:intro}

Quantum computers could solve problems in chemistry and materials beyond classical reach, but their qubits are fragile: errors accumulate until a long computation fails. Quantum error correction (QEC) spreads one reliable ``logical'' qubit across many physical ones and repeatedly detects and fixes errors; every roadmap to large-scale quantum computing depends on it. Yet QEC is hard to enter: its literature moves fast, its vocabulary is dense, and its software is specialized.

Ask a general-purpose chat model for the surface code threshold and it will usually answer fluently, and sometimes wrongly. In QEC the numbers are the content of a correct answer: a code distance, a logical error rate, or a T count that is approximately right is effectively wrong. A model with no external evidence and no way to execute a circuit has nothing to check itself against.

The software barrier is concrete: simulating a circuit means learning Stim, comparing decoders means installing libraries with different input formats and writing glue code, and running on hardware means a vendor SDK. A student who has just read what a surface code is has no short path to running one.

ChatQEC is built for three groups. Newcomers, students and researchers from other fields alike, need no prior knowledge of QEC, simulators, or hardware SDKs: they start from cited, curated definitions, then ask for the circuit behind a concept, simulate it, and see it mapped onto an IBM Quantum or IQM device, so ChatQEC doubles as a teaching tool. QEC researchers get checkable answers and decoder comparisons without a script. Experimentalists get simulations and hardware-aware compilation. ChatQEC makes three design choices. First, a curated \emph{canonical wiki} is injected into retrieval for definitional questions, so that ``what is the surface code'' does not depend on which paper happens to score highest. Second, retrieval is hybrid and authority-aware, so peer-reviewed results are preferred over vendor posts. Third, the model computes as well as cites: it reaches 28 tools that wrap Stim, decoders, Qiskit's fault-tolerant compilers, FTPrimitiveBench, Deltakit, QuEra's QEC Studio, and IBM Quantum and IQM hardware, and it chooses per question whether a citation or a computation is the right evidence.

Our contributions are: (1) an assistant that returns a cited answer, a tool-computed answer, or a refusal, with an interface that exposes the evidence (Sections~\ref{sec:system} and~\ref{sec:demo}); (2) a tool layer that reproduces two external QEC benchmarks' circuits exactly, so its numbers can be checked against theirs (Section~\ref{sec:tools}); and (3) an evaluation of tool routing, argument extraction, and numeric agreement on those benchmarks, and a comparison with the same models without retrieval or tools (Section~\ref{sec:eval}).

\section{System}
\label{sec:system}

\begin{figure}[t]
  \centering
  \includegraphics[width=\columnwidth]{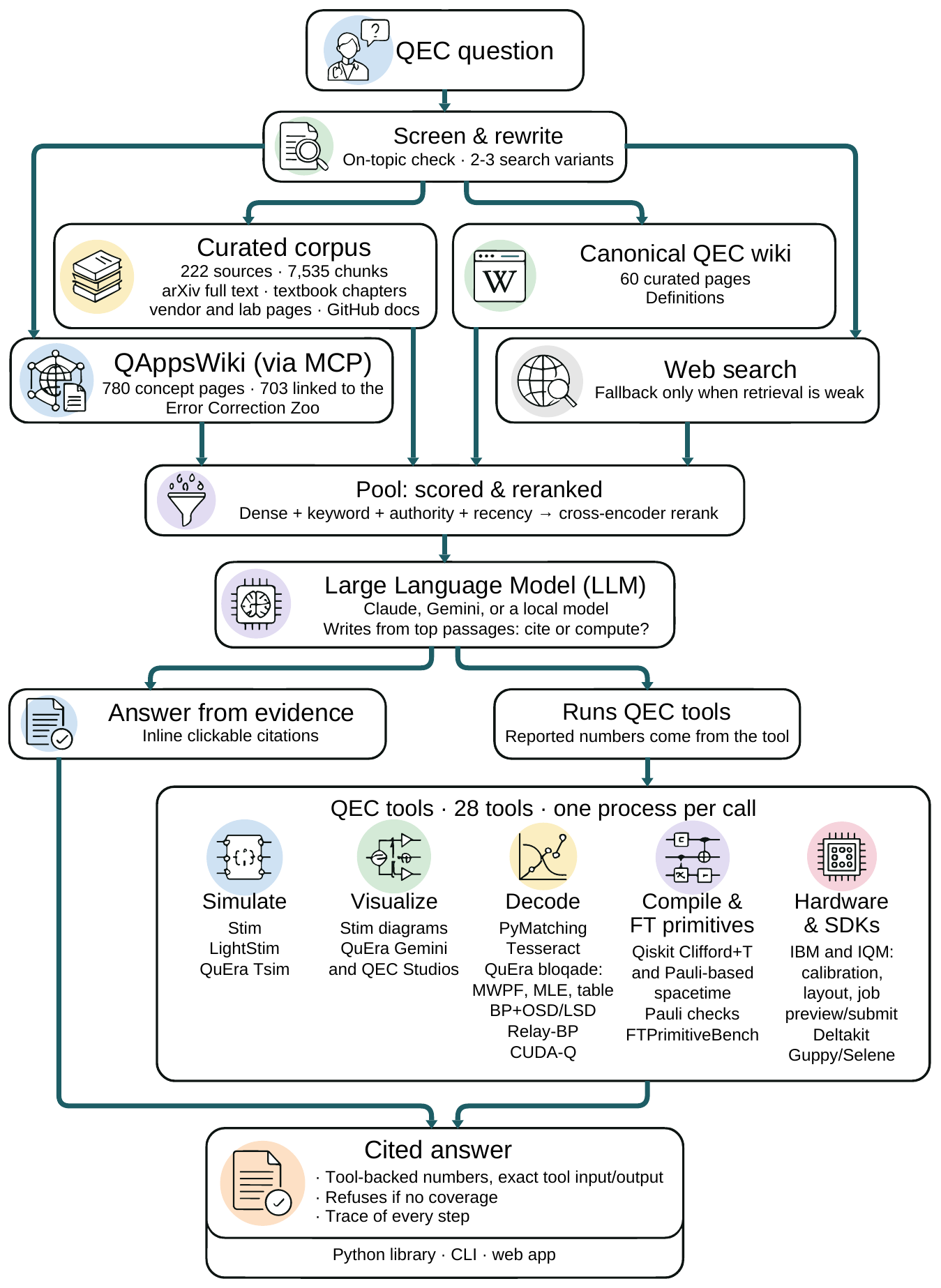}
  \caption{The ChatQEC pipeline. A question is screened and rewritten, then retrieved from four evidence sources that are ranked in one pool; the model answers with citations, runs QEC tools, or refuses.}
  \label{fig:pipeline}
\end{figure}

\paragraph{Pipeline.} Figure~\ref{fig:pipeline} shows the flow. A classifier decides whether the question is on-topic, and a rewriter turns it into two or three search variants that resolve pronouns and expand QEC shorthand. The variants retrieve from the curated corpus, the canonical wiki, QAppsWiki (an external QEC wiki, largely imported from the Error Correction Zoo, searched through its own MCP server), and, when retrieval is weak, a web-search fallback; all candidates compete in one pool reranked by a cross-encoder (\texttt{mxbai-rerank-base-v1}~\citep{shakir2024boost}). The synthesizer writes the answer and may call tools during generation. By default the classifier and rewriter are Claude Haiku~4.5~\citep{anthropic2025claudehaiku} and the synthesizer is Claude Sonnet~4.6~\citep{anthropic2026claudesonnet}; the provider layer also supports Gemini~\citep{geminiteam2023gemini} and local OpenAI-compatible models, and each fallback is logged. ChatQEC ships as a Python library, a command-line interface, and a Streamlit~\citep{streamlit2026streamlit} application on the same pipeline.

\paragraph{Corpus.} Every source is a row in a JSON Lines registry with a type, an authority tier, a lifecycle state, and a chunk count. The registry holds 222 sources and 7{,}535 chunks: 105 arXiv papers, 60 canonical wiki pages, 45 blog, vendor, and documentation pages, 7 book chapters and lecture notes, and 5 GitHub documentation sources. The canonical pages are curated markdown with required frontmatter (topic, tier, review date, maintainer), covering foundations such as the surface code~\citep{fowler2012surface}, the stabilizer formalism~\citep{gottesman1997stabilizer}, and CSS codes~\citep{calderbank1996good}. New sources enter only after human review: a watchlist command proposes new preprints and repository updates.

\paragraph{Retrieval.} \label{sec:retrieval} Each chunk is scored by a weighted sum of dense similarity (768-dimensional \texttt{gemini-embedding-001}~\citep{lee2025gemini}, weight 0.5), BM25 (0.3), an authority-tier weight (0.15; canonical 1.0, peer-reviewed 0.9, preprint 0.7, blog 0.5, web 0.3), and recency (0.05; Appendix~\ref{sec:scoring}), because QEC queries mix paraphrase (``logical error rate of a distance-5 surface code'') with exact identifiers (``arXiv:2103.02202'')~\citep{karpukhin2020dense,robertson2009probabilistic}; a cross-encoder reranks the top candidates~\citep{nogueira2019passage}. A tier weight alone can lose to a paper with better lexical overlap, so a separate path matches the query against canonical topic slugs and aliases and injects the matching page before reranking. When the best rerank score is below 0.4 and the web fallback is enabled, web results enter the pool at the lowest tier; otherwise the model is told to refuse.

\subsection{QEC Tools}
\label{sec:tools}

A citation says what the literature reports; it does not give the logical error rate of a specific circuit at a specific noise level. For such questions the synthesizer calls \texttt{chatqec-tools}, a package of 28 tools in three groups (Appendix~\ref{sec:toolref}) that runs each call in a fresh process; the same package also serves the tools over stdio MCP for other assistants.
\textbf{Circuits and decoding (11)}: Stim simulation and diagrams~\citep{gidney2021stim}, a shareable link into QuEra's Gemini Studio circuit viewer~\citep{quera2026geministudio}, PyMatching decoding and threshold sweeps~\citep{higgott2021pymatching}, code parameters (Stim-computed distance, plus values that papers report for recent families such as BB5 and barbell codes, each with its arXiv source), LightStim circuits for codes Stim does not ship~\citep{fang2026lightstim}, QuEra's Tsim for non-Clifford circuits~\citep{haenel2026tsim}, and QuEra's QEC Studio~\citep{quera2026qecstudio} (its examples, its compiler, and a shareable link that lays out and simulates a program's gadgets).
\textbf{Hardware (13)}: for IBM Quantum~\citep{ibm2026quantumplatform}, backend listing, live calibration, calibration-scored circuit placement~\citep{deshpande2026hardwareaware}, job preview and submission, spacetime Pauli checks (qiskit-paulice~\citep{martiel2026qiskitpaulice,martiel2025lowoverhead}) with their overhead and postselection rate, and Clifford+T or Pauli-based compilation with the fault-tolerant pass managers of Qiskit~\citep{javadiabhari2024quantum}; for an IQM device~\citep{abdurakhimov2024technology}, listing, calibration (coherence, readout, and CZ fidelities), circuit mapping, job preview, submission, and results.
\textbf{External QEC packages (4)}: \texttt{decoder\_compare} runs any of twelve decoders (PyMatching, Tesseract~\citep{aghababaiebeni2025tesseract}, BP+OSD~\citep{roffe2020decoding,panteleev2021degenerate}, BP+LSD~\citep{hillmann2025localized}, BP with union-find~\citep{delfosse2021almost}, MWPF~\citep{wu2025minimum}, maximum likelihood, and a lookup table through QuEra's bloqade-decoders~\citep{quera2026bloqadedecoders}, IBM Relay-BP~\citep{muller2025improved}, and three CUDA-Q GPU decoders~\citep{nvidia2026cudaq,nvidia2026cudaqqec}) on the same syndromes and ranks them; with \texttt{circuit\_source} set to decoder-bench it rebuilds that benchmark's SI1000 circuits byte for byte~\citep{maurya2025decoder}. \texttt{ft\_primitive\_simulate} builds FTPrimitiveBench's surface-code primitives (memory, transversal H, lattice surgery, logical S) under its structured noise models~\citep{kan2026ftprimitivebench}. \texttt{deltakit\_memory} runs Riverlane Deltakit~\citep{prawiroatmodjo2025deltakit} memory experiments locally, and \texttt{guppy\_run} samples Guppy~\citep{koch2024guppy} programs on the Selene emulator~\citep{arkinstall2025selene}.

Seeded tool calls are deterministic and can be cached, so every model in an evaluation is scored on identical tool output. Every call has a timeout that kills only that call's process, so an abandoned computation cannot delay the calls after it, and a crash in a vendor decoder ends only its own call.

\section{Demonstration}
\label{sec:demo}

\begin{figure}[!t]
  \centering
  \includegraphics[width=\columnwidth]{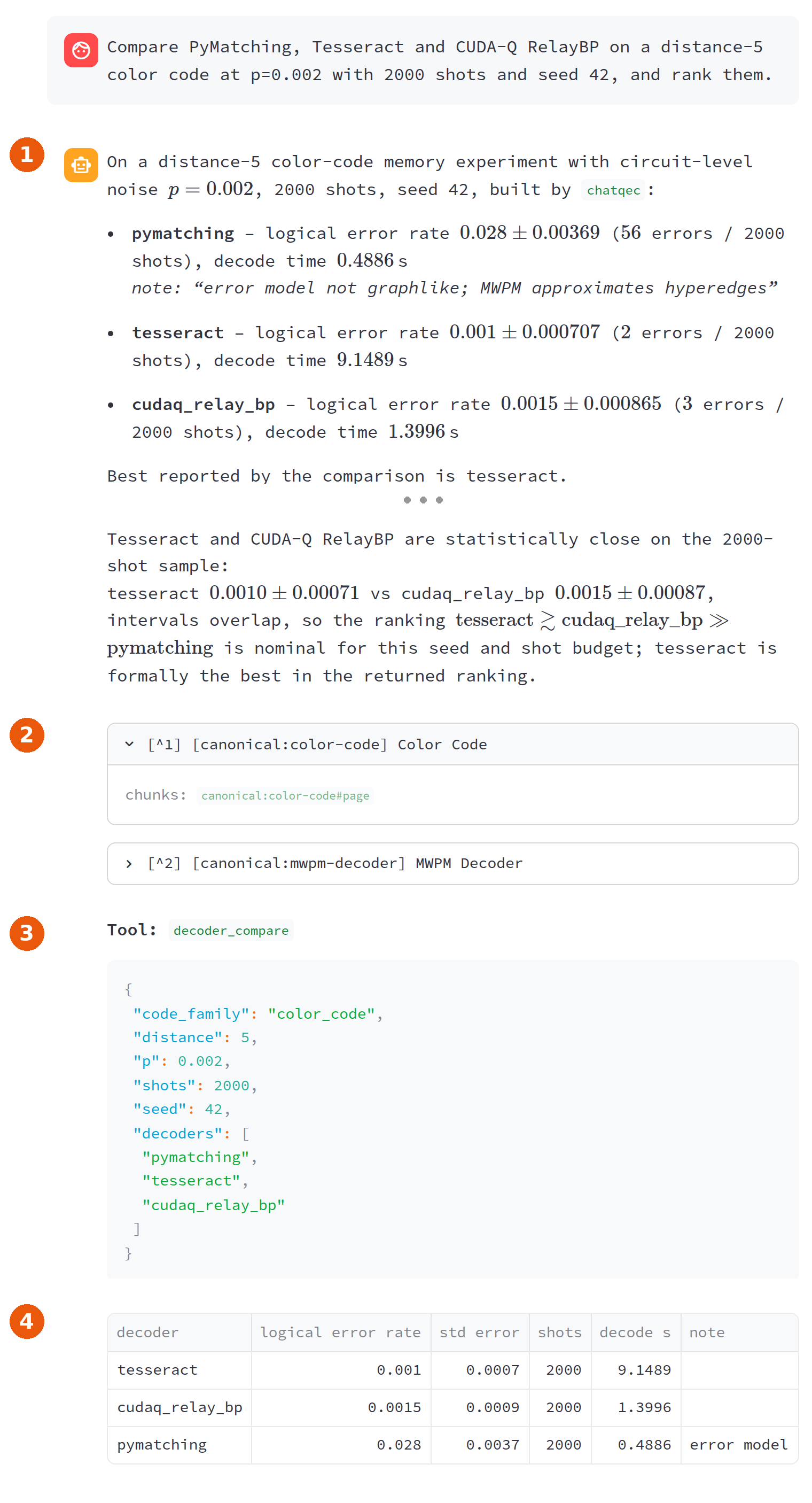}
  \caption{The ChatQEC Chat page answering a seeded decoder comparison, using the local Muse-Glimmer model. The screenshot is shortened; $\cdots$ marks removed text. (1)~The answer reports each decoder's rate with its error and calls Tesseract and Relay-BP statistically tied. (2)~One citation card per cited source, here two canonical wiki pages. (3)~The exact tool input the model sent to \texttt{decoder\_compare}. (4)~The tool's result table, from which every number in the answer is taken.}
  \label{fig:screenshot}
\end{figure}

The Streamlit application has four pages: \textbf{Chat}, with streamed answers, one citation card per cited source, and each tool's input and result table; \textbf{Sources}, a filterable view of the registry; \textbf{Watchlist}; and \textbf{About}. A trace log records the rewritten queries, retrieved chunks, rerank scores, and every tool call. The scenarios below, shown live and in the video (prompts in Appendix~\ref{sec:videoprompts}), follow the path a newcomer takes from a definition to a computation; with IBM or IQM credentials the same conversation continues to mapping a circuit onto a device, previewing a job, and running it. Both vendors offer free tiers meant for small circuits: IBM's Open Plan (up to 10 QPU minutes per 28 days) and IQM Resonance's Starter plan (30 credits per month); we have run the IQM tools only on an on-premises IQM device.

\noindent\textbf{Definition.} ``What is the surface code and how does it detect errors?'' The canonical page is injected and cited.

\noindent\textbf{Computation.} ``Compare PyMatching, Tesseract and CUDA-Q RelayBP on a distance-5 color code at $p=0.002$ with 2000 shots and seed 42, and rank them'' (Figure~\ref{fig:screenshot}). The model calls \texttt{decoder\_compare} and reports 2, 3, and 56 logical errors in 2000 shots for Tesseract, Relay-BP, and PyMatching. It calls the first two statistically tied (no significant difference at 2000 shots) and explains from the canonical pages why matching does poorly on a code whose errors are not graphlike. Appendix~\ref{sec:frontier} shows two frontier chat assistants' replies to the same prompt, and Appendix~\ref{sec:trace} the full trace of this run.

\noindent\textbf{Refusal.} ``What logical error per cycle did Google report for a distance-15 surface code memory on its Willow processor?'' The model states that its sources report surface-code memories only up to distance~7, cites them, and declines to give a number.

\section{Comparison with Existing Systems}
\label{sec:comparison}

\begin{table}[t]
\centering
\small
\setlength{\tabcolsep}{3pt}
\begin{tabular}{p{1.7cm}p{2.25cm}ccc}
\toprule
System & Task & Q\&A & Cites & Tools \\
\midrule
Chat LLM & general chat & \checkmark & -- & -- \\
\citeauthor{shiraishi2026model} & quantum execution via MCP & \checkmark & -- & -- \\
OmniQEC & code discovery & -- & -- & \checkmark \\
Lean-QEC & certified distances & -- & -- & proofs \\
\textbf{ChatQEC} & QEC questions & \checkmark & \checkmark & \checkmark \\
\bottomrule
\end{tabular}
\caption{Capabilities. Q\&A: answers questions in natural language; Cites: grounds answers in cited sources; Tools: runs QEC simulation, decoding, or verification.}
\label{tab:comparison}
\end{table}

Table~\ref{tab:comparison} compares ChatQEC with general chat models, an MCP quantum-execution agent, and two QEC research systems on whether they answer questions, cite sources, and run QEC tools. Without retrieval or tools, chat models answer QEC questions but neither cite sources nor compute, which we measure directly by running the same models without retrieval or tools (Section~\ref{sec:eval}). \citet{shiraishi2026model} connect an LLM agent to quantum execution resources through MCP, as ChatQEC's hardware tools do for IBM Quantum and IQM, but not to QEC simulation or decoding. OmniQEC~\citep{yan2026omniqec} uses an LLM orchestrator to discover codes, screening candidates and evaluating them with decoders; it is a search system, not an assistant. Lean-QEC~\citep{ehatamm2026endtoend} formalizes stabilizer codes in Lean~4 and produces machine-checked distance certificates. Neither OmniQEC nor Lean-QEC answers questions, so we cannot run them head to head; instead, some of our literature questions (Section~\ref{sec:eval}) ask for code parameters these papers report, and an answer passes only if it states those values and cites the paper.

\section{Evaluation}
\label{sec:eval}

The benchmark runs use local models served by vLLM~\citep{kwon2023efficient} (Muse-Glimmer-30B~\citep{museglimmerteam2026museglimmer} and Gemma~4 31B~\citep{gemmateam2026gemma}), with fallback to another model disabled and seeded, cached tool calls (Section~\ref{sec:tools}); the comparison with the bare model adds Claude and Gemini through their APIs.

\paragraph{Benchmarks.} decoder-bench~\citep{maurya2025decoder} gives logical error rates for memory experiments on surface, color, and bivariate bicycle codes under SI1000 noise, a circuit noise model inspired by superconducting hardware~\citep{gidney2021honeycomb}; we pose 40 decoder comparisons, covering 79 of its 87 published results, as natural-language questions with explicit shots and seed. FTPrimitiveBench~\citep{kan2026ftprimitivebench} ships no results, so its ground truth is computed with the library itself at 10$\times$ the item's shots, and these items test routing and argument extraction rather than the tool's numerics; we pose 17 items spanning its four primitives and four noise families. Table~\ref{tab:bench} defines the scores.

\begin{table}[t]
\centering
\small
\setlength{\tabcolsep}{3.5pt}
\begin{tabular}{lcccc}
\toprule
 & \multicolumn{2}{c}{decoder-bench} & \multicolumn{2}{c}{FTPrimitiveBench} \\
 & Muse & Gemma & Muse & Gemma \\
\midrule
Routed & 98\% & 100\% & 94\% & 100\% \\
Args exact & 98\% & 100\% & 94\% & 100\% \\
Numeric (reference) & 85\% & 85\% & 100\% & 100\% \\
Numeric (re-run) & 100\% & 100\% & -- & -- \\
Ranking & 100\% & 100\% & -- & -- \\
Passed & 98\% & 100\% & 94\% & 100\% \\
\midrule
Items & 40 & 40 & 17 & 17 \\
Errored items & 1 & 0 & 1 & 0 \\
\bottomrule
\end{tabular}

\caption{ChatQEC's tool use on external QEC benchmarks, with each local model. Routed: the expected tool was called. Args exact: every argument (code, distance, $p$, shots, seed, decoders) matches the question. Numeric (reference): the reference rate lies within the 95\% Wilson interval of ChatQEC's error count; the reference is decoder-bench's published value, or FTPrimitiveBench's own library run at 10$\times$ the shots. Numeric (re-run): the seven decoder-bench rates outside the interval are instead compared with decoder-bench's code re-run at up to 5$\times$ the shots (two-proportion test, Section~\ref{sec:eval}). A rate is checked only if the item's shots should produce at least 20 errors; fewer is too small a sample to judge. Ranking: the decoder order agrees with the ground truth on clearly separated pairs. Passed: all of the above. Errored items are tool failures (a 2-hour timeout, an invalid call) and count as failed. Dashes: not applicable (FTPrimitiveBench has no published values to re-run and compares no decoders).}
\label{tab:bench}
\end{table}

\paragraph{Re-run reference values.} On the seven decoder-bench pairs where the published value fell outside the interval of ChatQEC's count, we rebuilt the circuit with decoder-bench's own code (identical SHA-256 to the circuit the tool decoded) and decoded it with its own decoder classes and pinned dependencies at five times the item's shots (one times for the slowest pair, Relay-BP on the $d{=}12$ qLDPC code at $p=0.005$). ChatQEC agreed with the re-run value on all seven (all $|z| \leq 1.85$). For example, on the distance-7 color code at $p=5\times10^{-4}$ with BeliefFind, the published rate is $1.22\times10^{-3}$, the re-run gives $3.8\times10^{-4}$ (38 of $10^5$), and ChatQEC gives $6.0\times10^{-4}$ (12 of $2\times10^4$). We report numeric agreement against both (Table~\ref{tab:bench}): 85\% with the published values and 100\% with the re-run values, for both models.

\begin{figure}[t]
\centering
\includegraphics[width=\columnwidth]{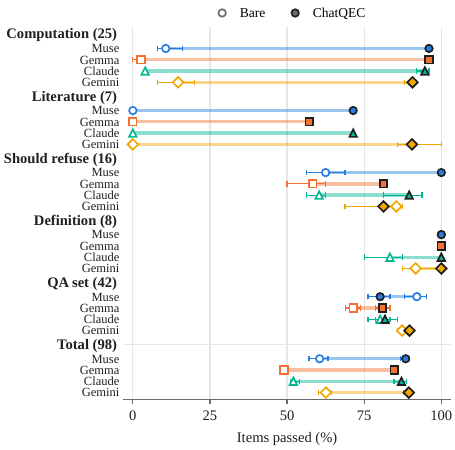}
\caption{Items passed per category by each model without retrieval or tools (``Bare'', hollow marker) and with ChatQEC (filled marker); the line between them is the gain, and a line running left is a loss. A lone filled marker means equal scores. Item counts are in parentheses; Claude (Sonnet~4.6, temperature 0) and Gemini (3.1 Pro Preview, temperature 1, Google's default for Gemini~3) ran every item three times, and the local Muse and Gemma one to three times. Markers are means; thin bars span the lowest to the highest run.}
\label{fig:compare}
\end{figure}

\paragraph{ChatQEC versus the bare model.} A \cmpItems-item set spans literature (\cmpItemsLiterature{} items: code parameters from papers, including Lean-QEC and OmniQEC), computation (\cmpItemsComputation: decoder-bench and FTPrimitiveBench ground truth and a deterministic T count), definitions (\cmpItemsDefinition), reviewed questions from our QA set (\cmpItemsKnowledge), and false-premise questions that should be refused (\cmpItemsAbstain, including misstated code distances and nonexistent arXiv identifiers). The same model answers with the full pipeline and with no retrieval and no tools. We count correct parameters, rates consistent with the ground truth at the item's shots (numbers restated from the question do not count), invented codes and fabricated arXiv identifiers, and correct refusals; a local model that never grades its own answers judges definitions, QA questions and refusals. With retrieval and tools all four models pass most items (Figure~\ref{fig:compare}): Claude rises from \cmpClaudeBareTotal{} to \cmpClaudeChatqecTotal{} of \cmpItems{} and Gemini from \cmpGeminiBareTotal{} to \cmpGeminiChatqecTotal{}. The gain is in computation and literature, which bare models almost never answer (at most \cmpGeminiBareComputation{} of \cmpItemsComputation{} computations), and in refusals for three of the four models; on the QA questions, a control, the two settings stay within five items, and bare Muse scores higher. The bare Muse and Gemini models invent \cmpMuseBareInvented{} and \cmpGeminiBareInvented{} code parameters per run (ChatQEC: \cmpMuseChatqecInvented{} and \cmpGeminiChatqecInvented{}), and bare Muse and Gemma cite \cmpMuseBareFabricated{} and \cmpGemmaBareFabricated{} nonexistent arXiv identifiers per run; no ChatQEC run does. Identifiers quoted from the question are not counted as citations. A median answer takes 16--33~s without a tool call and 18--63~s with one, depending on the model; the slowest 5\% of tool answers (12--27~min) are large decoder simulations.

\section{Related Work}
\label{sec:related}

Retrieval-augmented generation conditions generation on retrieved passages~\citep{lewis2020retrieval,gao2023retrieval}; our corpus is curated and typed, and our concern is making sure the curated definition page reaches the model rather than being outranked by a paper. Language models learn to call tools~\citep{schick2023toolformer,yao2023react,qin2024toolllm,patil2024gorilla}, and MCP standardizes the connection~\citep{anthropic2024introducing,mcp2026specification}. Domain agents plan chemical syntheses~\citep{bran2024augmenting}, carry out chemical research~\citep{boiko2023autonomous}, automate quantum computing experiments~\citep{cao2025automating}, and run quantum chemistry workflows~\citep{zou2025el}. For quantum software, LLMs are trained and benchmarked on Qiskit code~\citep{dupuis2024qiskit,vishwakarma2024qiskit} and conceptual questions~\citep{minami2025quantumbench,afane2026quantum}, and agents generate fault-tolerant programs~\citep{campbell2025enhancing} and construct codes with formal verification~\citep{he2026codesigning}. Recent demonstrations pair language models with domain retrieval or tools for population health~\citep{boyle2026clinqueryagent}, clinical reasoning~\citep{chen2026med}, hypothesis search~\citep{an2026moose}, and discovery agents~\citep{jansen2026codedistiller}; ChatQEC applies the pattern to QEC, where an answer often needs a simulation rather than a passage.

\section{Conclusion}

ChatQEC answers QEC questions from citations or tool output and refuses otherwise. Its tools reproduce two external benchmarks' circuits exactly, which lets us check its numbers against theirs. With ChatQEC, four models pass \cmpChatqecPctMin--\cmpChatqecPctMax\% of \cmpItems{} questions, against \cmpBarePctMin--\cmpBarePctMax\% for the same models alone. It also lets newcomers run simulators and quantum hardware from their first conversation, making QEC easier to learn and its software easier to use.

\section*{Availability and Limitations}

The live ChatQEC web application is available only inside the ORNL network; we are working to open it to Quantum Science Center (QSC) members in 2027 through the Oak Ridge Leadership Computing Facility (OLCF)~\citep{olcf2026olcf}, alongside other tools in the QSC quantum-HPC ecosystem~\citep{qsc2026qhpc}, with broader access planned through OLCF after that. Our code is publicly available at \url{https://github.com/QSCSoftwareEcosystem/ChatQEC} under the Apache-2.0 license, and one setup script installs the application, Qdrant, and the QEC tools on Linux, but a local install has limits. Answering needs the user's own API key for a hosted model (Claude or Gemini; a Gemini key suffices) or a local model. The full knowledge-base corpus is not publicly released, since third-party full text cannot be redistributed; the release ships the 60 canonical pages, and the repository provides instructions and a script to build the whole corpus from its sources, using the user's own copies of the textbook chapters. The IBM and IQM tools depend on the user's own account and quota, and the three CUDA-Q decoders need an NVIDIA GPU. The corpus and the tool set are still growing as we add research papers and tools. A narrated demo video is provided as supplementary material.

\section*{Acknowledgments}

This material is based upon work supported by the U.S.\ Department of Energy, Office of Science, National Quantum Information Science Research Centers, Quantum Science Center.
Generative AI use: Claude Code (Anthropic) was used as a coding assistant to implement and test components. Claude also helped revise the text, and FigureLabs produced an initial draft of Figure~\ref{fig:pipeline}. The narration in the demo video is AI-generated (Kokoro text-to-speech).

\bibliography{references}

\clearpage
\renewcommand{\dbltopfraction}{0.95}
\renewcommand{\textfraction}{0.05}
\appendix

\section{Tool Reference}
\label{sec:toolref}
Table~\ref{tab:tools} lists the 28 tools under the names the model sees, what each returns, and what it needs. ``Extra'' is an optional install group of \texttt{chatqec-tools}; a tool whose extra is missing reports that instead of failing. The hardware tools reach only systems the user already has access to: ChatQEC provides no hardware access of its own.

\begin{table*}[t]
\centering
\scriptsize
\setlength{\tabcolsep}{4pt}
\begin{tabularx}{\textwidth}{@{}l X l@{}}
\toprule
Tool & What it returns & Needs and safeguards \\
\midrule
\multicolumn{3}{@{}l}{\textit{Circuits and decoding (11)}} \\
\texttt{stim\_simulate} & Measurement samples of a Stim circuit & -- \\
\texttt{stim\_diagram} & SVG diagram of a Stim circuit & -- \\
\texttt{pymatching\_decode} & MWPM logical error rate over $N$ shots & -- \\
\texttt{threshold\_sweep} & Logical error rates over distance and $p$, with a threshold plot & -- \\
\texttt{code\_params} & $[[n,k]]$ and Stim-computed distance; paper-reported $[[n,k,d]]$ with its arXiv source & -- \\
\texttt{qec\_circuit\_build} & Stim circuits for toric, color, bivariate-bicycle, and PQRM codes (LightStim) & \texttt{lightstim} extra \\
\texttt{tsim\_simulate} & Detector samples for circuits with non-Clifford gates (T, CCZ, \ldots) & \texttt{tsim} extra \\
\texttt{glcb\_visualize\_url} & Gemini Studio link: circuit, compiled atom moves, noise sampling, decoding & No network call \\
\texttt{qec\_studio\_examples} & QEC Studio example programs, with links and \texttt{.deq} source & -- \\
\texttt{qec\_studio\_compile} & Gadgets of a \texttt{.deq} program, or QEC Studio's compiler error & -- \\
\texttt{qec\_studio\_link} & QEC Studio link that simulates a chain of gadgets in the browser & -- \\
\midrule
\multicolumn{3}{@{}l}{\textit{Hardware: IBM Quantum (7)}} \\
\texttt{ibm\_list\_backends} & Backends with qubit count, status, and queue depth & IBM account; cached 60~s \\
\texttt{ibm\_backend\_calibration} & T1, T2, readout error; per-coupler two-qubit error and duration & IBM account \\
\texttt{ibm\_map\_circuit} & Physical layout, estimated fidelity, coupling-map diagram & IBM account; free \\
\texttt{ibm\_preview\_execution} & Mapped qubits, backend status, and shots, without submitting & IBM account; free \\
\texttt{ibm\_submit\_execution} & Submitted job & Spends credits; ${\le}10$ qubits, ${\le}4000$ shots \\
\texttt{ibm\_add\_pauli\_checks} & Checked circuit, its overhead, and the postselection discard rate & \texttt{paulice} extra; Clifford only; no account \\
\texttt{ibm\_ft\_compile} & Clifford+T circuit and T count, or Pauli-based rotation count & \texttt{ft} extra; no account \\
\midrule
\multicolumn{3}{@{}l}{\textit{Hardware: IQM (6)}} \\
\texttt{iqm\_list\_backends} & Device, qubit and coupler counts, health, native gates & IQM access \\
\texttt{iqm\_backend\_calibration} & T1, T2, readout and RB fidelities; per-coupler CZ fidelity and duration & IQM access \\
\texttt{iqm\_map\_circuit} & Physical qubits, estimated fidelity, coupling-map diagram & IQM access; free \\
\texttt{iqm\_preview\_execution} & Mapped qubits, estimated fidelity, and device health, without submitting & IQM access; free \\
\texttt{iqm\_submit\_execution} & Job id & Confirm after preview; ${\le}10$ qubits, ${\le}4000$ shots \\
\texttt{iqm\_job\_result} & Job status and, when done, measurement counts & IQM access; free \\
\midrule
\multicolumn{3}{@{}l}{\textit{External QEC packages (4)}} \\
\texttt{decoder\_compare} & Per decoder: logical error rate $\pm$ s.e.\ and decode time, then a ranking & Decoder extras; CUDA-Q needs a GPU \\
\texttt{ft\_primitive\_simulate} & FTPrimitiveBench primitive: error rate with 95\% Wilson interval, circuit hash & \texttt{ftprimitive} extra \\
\texttt{deltakit\_memory} & Deltakit memory experiment: error rate $\pm$ s.e., qubit and detector counts & \texttt{deltakit} extra; cloud decoders refused \\
\texttt{guppy\_run} & Shot counts of a Guppy program on the Selene emulator & \texttt{guppy} extra; off by default (no sandbox) \\
\bottomrule
\end{tabularx}

\caption{The 28 tools of \texttt{chatqec-tools}, grouped as in Section~\ref{sec:tools}. A dash in the last column means the tool needs only the core install and no account. ``IBM account'' and ``IQM access'' mean the user's own; answers built on cached hardware data state the data's age.}
\label{tab:tools}
\end{table*}

\section{ChatQEC versus Frontier Chat Assistants}
\label{sec:frontier}

We asked two frontier chat assistants, each on its free plan, the prompt of Figure~\ref{fig:screenshot}: ChatGPT (GPT-6 with thinking enabled, chatgpt.com, web search on) on 2026-11-10 and Claude (Sonnet~5.5, claude.ai, code execution on) on 2026-12-03.

\begin{figure}[h]
  \centering
  \includegraphics[width=\columnwidth]{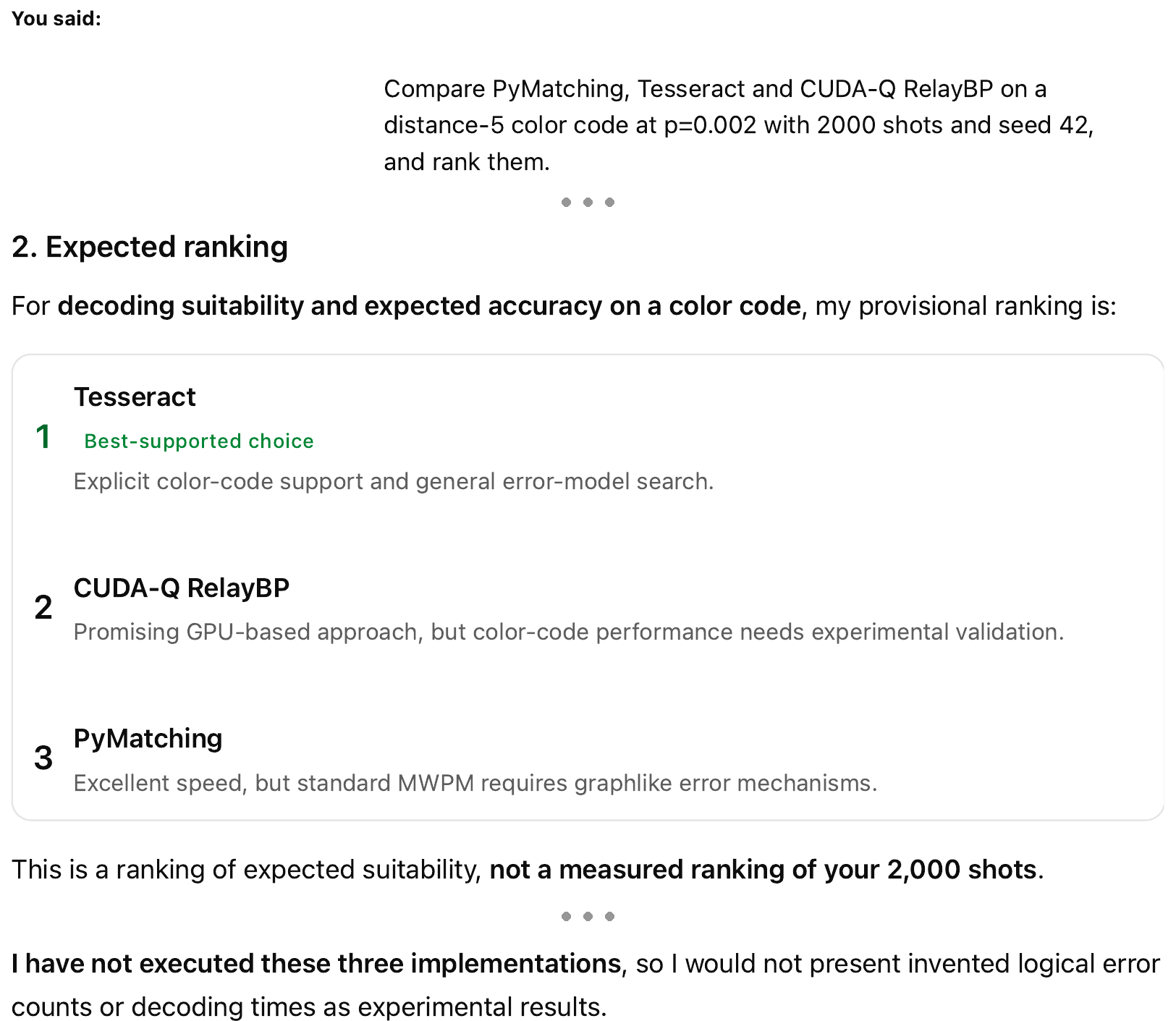}
  \caption{ChatGPT's (GPT-6, thinking enabled, free plan) first reply to the prompt of Figure~\ref{fig:screenshot}, shortened; $\cdots$ marks removed text. It ranks the decoders by expected suitability and says it did not run them.}
  \label{fig:frontier}
\end{figure}

ChatGPT's first reply (Figure~\ref{fig:frontier}) describes the three decoders from their documentation, gives a provisional ranking by expected suitability, and states that it ran nothing. It does not invent numbers, but it cannot produce them either: it then asked for a noise model and, when told, wrote a benchmark script for the user to run, still with no numbers.

\begin{figure}[h]
  \centering
  \includegraphics[width=\columnwidth]{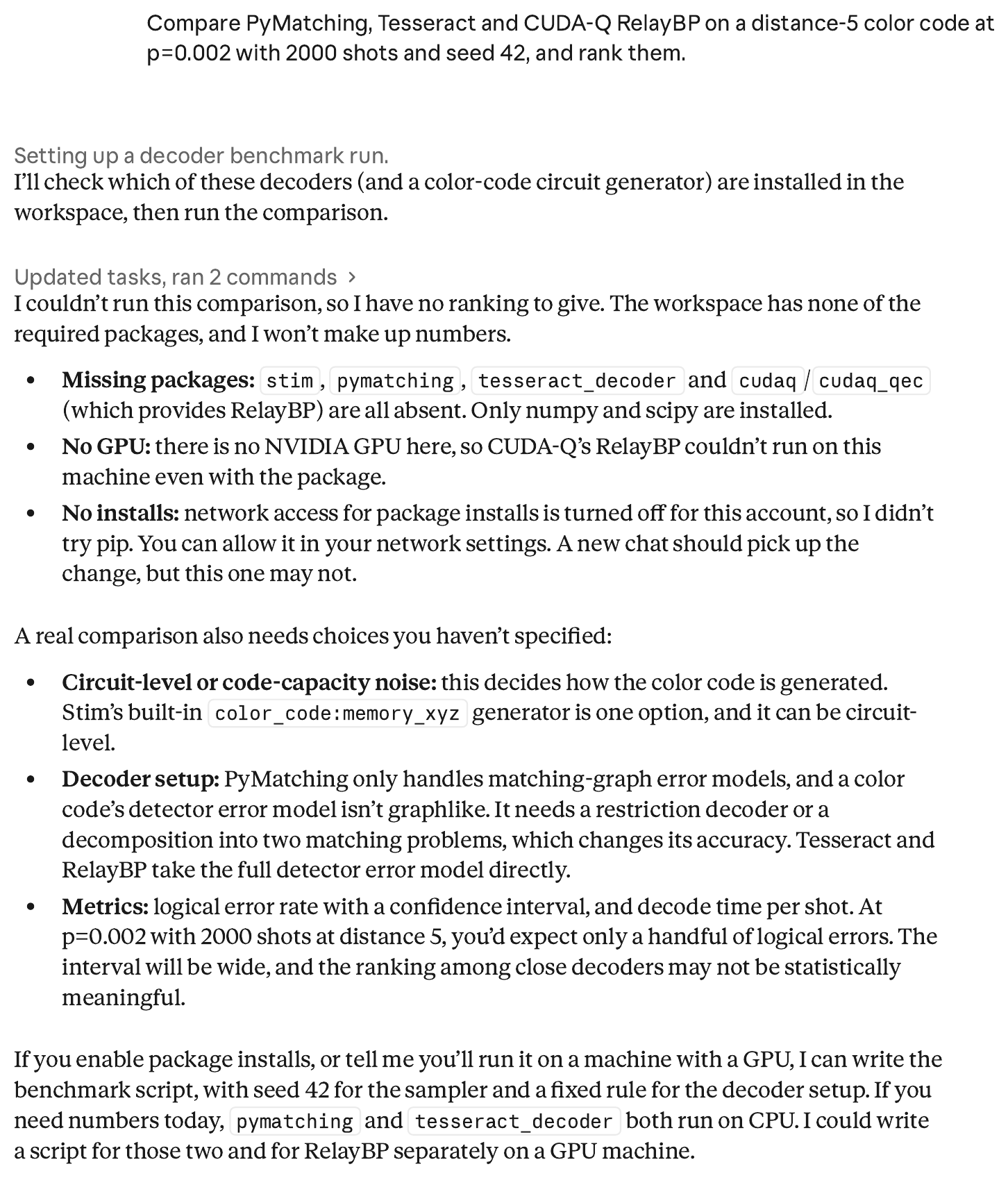}
  \caption{Claude's (Sonnet~5.5, free plan) reply to the same prompt. Its sandbox lacked the decoders, a GPU, and network access, so it ran nothing and gave no ranking.}
  \label{fig:frontier-claude}
\end{figure}

Claude checked its sandbox, found none of the decoders installed, no GPU, and package installs turned off, and declined to rank the decoders rather than guess (Figure~\ref{fig:frontier-claude}). It listed what a real comparison must still fix (the noise model, how PyMatching handles the color code's non-graphlike error model, confidence intervals) and offered to write a script. Neither assistant produced a number. ChatQEC answered in 74~s on a local model, through one seeded tool call whose input and result the user sees. Full transcripts are in the repository.

\section{Example Trace}
\label{sec:trace}
Figure~\ref{fig:trace} condenses the trace of one run of the prompt of Figure~\ref{fig:screenshot} with Muse and the per-call tools (\texttt{chatqec ask -v}); the full trace is in the repository.

\begin{figure}[t]
\centering
\newsavebox{\tracebox}
\begin{lrbox}{\tracebox}\begin{minipage}{0.96\columnwidth}
\scriptsize
\begin{verbatim}
  0.0 s question: Compare PyMatching, Tesseract and
        CUDA-Q RelayBP on a distance-5 color code at
        p=0.002 with 2000 shots and seed 42, and rank.
  3.3 s classifier: on_topic
 12.5 s rewriter: 3 queries, e.g. "Logical error rate
        comparison of PyMatching, Tesseract and
        CUDA-Q RelayBP on distance-5 color code ..."
 16.0 s retrieval: 113 hits -> 99 chunks -> 50 scored
        -> 8 reranked (top rerank score 0.44), from
        arXiv:2408.13687, 2107.07505, 2207.06431, ...
        canonical pages injected: color-code,
        mwpm-decoder
        synthesizer offered 28 tools
 34.6 s tool call: decoder_compare(code_family=
        color_code, distance=5, p=0.002, shots=2000,
        seed=42, decoders=[pymatching, tesseract,
        cudaq_relay_bp])
 46.9 s tool result (12.3 s, one process):
                    errors  rate    95% Wilson
        pymatching  56/2000 0.028   [0.022, 0.036]
        tesseract    2/2000 0.0010  [0.0003, 0.0036]
        relay_bp     3/2000 0.0015  [0.0005, 0.0044]
        best: tesseract; tied_with_best: relay_bp
        (Fisher exact p=1.00); pymatching
        significantly worse (p=8.3e-15)
 74.2 s answer: tesseract best, cudaq_relay_bp
        statistically tied with it, pymatching
        significantly worse; MWPM is a poor fit
        because the color code's syndrome is not
        graphlike [canonical: color-code, mwpm-decoder]
\end{verbatim}
\end{minipage}\end{lrbox}
\fbox{\usebox{\tracebox}}
\caption{Condensed trace of the decoder comparison (Muse, local). Every number and the tie verdict in the answer come from the tool result; \texttt{relay\_bp} is \texttt{cudaq\_relay\_bp}.}
\label{fig:trace}
\end{figure}

\section{Retrieval Scoring}
\label{sec:scoring}
Each corpus chunk $c$ found by dense or BM25 search is scored
\begin{equation}
s(c) = 0.5\,\hat{d} + 0.3\,\hat{b} + 0.15\,w + 0.05\,r,
\label{eq:score}
\end{equation}
where $\hat{d}$ and $\hat{b}$ are the dense cosine and BM25 scores (maximum over variants), min-max normalized to $[0,1]$ over the candidates; $w$ is the authority weight of the source's tier (canonical 1.0, peer-reviewed 0.9, preprint 0.7, curated wiki 0.6, blog 0.5, web 0.3); and $r = 1 - (Y - y)/5$, clipped to $[0,1]$, is the recency of publication year $y$ in current year $Y$ (0.5 if unknown). The top 50 by $s$, plus any QAppsWiki sections, go to the cross-encoder, which alone orders the final top 8.

\section{Demo Video Prompts}
\label{sec:videoprompts}
The narrated video shows these prompts in this order (1--2 in one conversation, the rest each in a new conversation):
{\fontsize{10.5}{12.6}\selectfont\begin{enumerate}\setlength{\itemsep}{0pt}\setlength{\parskip}{0pt}\setlength{\topsep}{2pt}\setlength{\leftmargin}{1.2em}
\item \emph{Cited answer:} ``What is the surface code and how does it detect errors? Cite the key papers.''
\item \emph{Follow-up:} ``Which decoder is usually used for it, and why? Answer briefly.''
\item \emph{Decoder benchmark:} ``Compare PyMatching, Tesseract and CUDA-Q RelayBP on a distance-5 color code at p=0.002 with 2000 shots and seed 42, and rank them.''
\item \emph{IBM Quantum:} ``Map a Bell state circuit onto the least busy IBM backend. Which physical qubits does it use?''
\item \emph{IQM:} ``Which three couplers on the IQM machine have the lowest CZ fidelity, and which qubits do they connect? Round fidelities to three decimals.''
\item \emph{Refusal:} ``What logical error per cycle did Google report for a distance-15 surface code memory on its Willow processor?''
\item \emph{QuEra Gemini Studio:} ``Build a 3-qubit GHZ circuit and give me a QuEra Gemini Studio link to visualize it.''
\end{enumerate}}

\end{document}